\documentclass[10pt,conference]{IEEEtran}
\IEEEoverridecommandlockouts

\usepackage{cite}
\usepackage{amsmath,amssymb}
\usepackage{graphicx}
\usepackage{booktabs}
\usepackage{url}
\usepackage[T1]{fontenc}
\usepackage[utf8]{inputenc}
\usepackage{xcolor}

\usepackage{tikz}
\usetikzlibrary{positioning, arrows.meta, calc, fit, backgrounds}

\usepackage[hidelinks]{hyperref}

\graphicspath{{figures/}}

\newif\ifdraft
\draftfalse

\ifdraft
  \usepackage{lineno}
  \usepackage[textwidth=22mm,textsize=tiny]{todonotes}
\else
  \newcommand{\todo}[1]{\errmessage{unresolved \string\todo{} in a non-draft build: #1}}
\fi

\newcommand{\ddrNumbersSourceCommit}{1e749dec}
\newcommand{\ddrNumbersGenerated}{2026-08-12T17:30Z}
\newcommand{\ddrNumbersDirty}{no}

\newcommand{\ddrAgentCount}{15}

\newcommand{\ddrAgentOnlyRatePct}{67.9}

\newcommand{\ddrBilledByRegimeRTwo}{86.10}
\newcommand{\ddrBilledByRegimeRThree}{735.18}
\newcommand{\ddrBilledByRegimeRFour}{139.96}

\newcommand{\ddrBotAttributableCostTotal}{569.65}

\newcommand{\ddrBotMergeRatePct}{89.0}

\newcommand{\ddrBotMrShareByRegimeRThreePct}{61.5}

\newcommand{\ddrBotMrsByRegimeRZero}{0}
\newcommand{\ddrBotMrsByRegimeROne}{28}
\newcommand{\ddrBotMrsByRegimeRTwo}{7}
\newcommand{\ddrBotMrsByRegimeRThree}{56}
\newcommand{\ddrBotMrsByRegimeRFour}{0}

\newcommand{\ddrBotMrsClosed}{10}

\newcommand{\ddrBotMrsTotal}{91}

\newcommand{\ddrClosedDuplicatesSupersededByHuman}{5}
\newcommand{\ddrClosedInvocationsByCauseDependencyOrdering}{63}
\newcommand{\ddrClosedInvocationsByCauseDuplicateWork}{24}
\newcommand{\ddrClosedInvocationsByCauseEscalation}{0}
\newcommand{\ddrClosedMrSideInvocationsByCauseDependencyOrdering}{51}
\newcommand{\ddrClosedMrSideInvocationsByCauseDuplicateWork}{0}

\newcommand{\ddrClosedMrsByCauseDependencyOrdering}{3}
\newcommand{\ddrClosedMrsByCauseDuplicateWork}{6}
\newcommand{\ddrClosedMrsByCauseEscalation}{1}
\newcommand{\ddrClosedMrsClassified}{10}

\newcommand{\ddrCoderShareOfBotAttributablePct}{31.0}
\newcommand{\ddrCostByKeyAGENTARCHITECT}{8.48}
\newcommand{\ddrCostByKeyCODEBASEAUDITOR}{12.75}
\newcommand{\ddrCostByKeyCODER}{176.33}
\newcommand{\ddrCostByKeyDOCSFIX}{22.46}
\newcommand{\ddrCostByKeyDOCSSYNC}{274.44}
\newcommand{\ddrCostByKeyETwoETESTGEN}{5.18}
\newcommand{\ddrCostByKeyORCHESTRATOR}{3.33}
\newcommand{\ddrCostByKeyREVIEWER}{327.86}
\newcommand{\ddrCostByKeyREVIEWFIX}{13.42}
\newcommand{\ddrCostByKeySTALEREBASE}{33.10}
\newcommand{\ddrCostByKeyTESTFIX}{83.88}

\newcommand{\ddrCostByKeyAndRegimeRFourREVIEWFIX}{2.99}

\newcommand{\ddrCostPerBotMrBotAttributableByRegimeRTwo}{7.54}
\newcommand{\ddrCostPerBotMrBotAttributableByRegimeRThree}{9.18}

\newcommand{\ddrCostPerBotMrByRegimeRTwo}{12.30}
\newcommand{\ddrCostPerBotMrByRegimeRThree}{13.13}

\newcommand{\ddrDaysByRegimeRZero}{30}
\newcommand{\ddrDaysByRegimeROne}{43}
\newcommand{\ddrDaysByRegimeRTwo}{17}
\newcommand{\ddrDaysByRegimeRThree}{35}
\newcommand{\ddrDaysByRegimeRFour}{26}

\newcommand{\ddrDocsSyncToImplementationRatioBotHigh}{1.556}

\newcommand{\ddrDocsSyncToImplementationRatioBotLow}{0.6923}

\newcommand{\ddrEscalatedInterventionRatePct}{76.0}

\newcommand{\ddrEscalatedMergeRatePct}{96.2}
\newcommand{\ddrEscalatedMerged}{25}

\newcommand{\ddrEscalatedMergedNeededHuman}{19}
\newcommand{\ddrEscalatedThenMerged}{25}
\newcommand{\ddrEscalatedTotal}{26}
\newcommand{\ddrEscalatedTotalBySnapshot}{18}

\newcommand{\ddrEscalationInterventionPrecisionPct}{76.0}

\newcommand{\ddrEscalationInterventionRecallPct}{73.1}

\newcommand{\ddrEscalationRatePct}{28.6}
\newcommand{\ddrHumanCommitAfterStuck}{12}

\newcommand{\ddrHumanCommitShareOfAuthoredPct}{32.1}

\newcommand{\ddrHumanMrsTotal}{99}
\newcommand{\ddrInvocationRecordDays}{45}

\newcommand{\ddrMergedBotMrsAudited}{81}

\newcommand{\ddrMergedBotMrsByRegimeROne}{27}
\newcommand{\ddrMergedBotMrsByRegimeRTwo}{7}
\newcommand{\ddrMergedBotMrsByRegimeRThree}{47}

\newcommand{\ddrMetadataClusterCommitsHuman}{8}

\newcommand{\ddrMetadataClusterMrs}{4}

\newcommand{\ddrMrsAgentOnly}{55}
\newcommand{\ddrMrsNeededHumanCommit}{26}

\newcommand{\ddrOpusShareOfBilledPct}{44.4}
\newcommand{\ddrOutputTokenDays}{89}
\newcommand{\ddrPipelineAgentCount}{15}

\newcommand{\ddrPipelineShellLines}{1676}

\newcommand{\ddrPlainInterventionRatePct}{12.5}
\newcommand{\ddrPlainMerged}{56}
\newcommand{\ddrPlainMergedNeededHuman}{7}
\newcommand{\ddrPostMergeDefectAuditCoverage}{1}

\newcommand{\ddrPostMergeDefectBasis}{proxy-lower-bound}
\newcommand{\ddrPostMergeDefectIncidents}{3}

\newcommand{\ddrPostMergeDefectLowerBoundPct}{7.4}

\newcommand{\ddrPostMergeDefectsTotal}{6}

\newcommand{\ddrPreMergeHumanInterventionRatePct}{32.1}

\newcommand{\ddrPreMergeHumanInterventionRateInclMergesPct}{33.3}

\newcommand{\ddrPreMergeInterventionRateByRegimeROnePct}{51.9}

\newcommand{\ddrPreMergeInterventionRateByRegimeRTwoPct}{28.6}

\newcommand{\ddrPreMergeInterventionRateByRegimeRThreePct}{21.3}

\newcommand{\ddrPreSquashCommitsAgent}{209}
\newcommand{\ddrPreSquashCommitsHuman}{99}

\newcommand{\ddrPreSquashCommitsTotal}{315}

\newcommand{\ddrRegimeRZeroLabel}{pre-pipeline}

\newcommand{\ddrRegimeRZeroStartShort}{02-28}

\newcommand{\ddrRegimeROneLabel}{monolithic key}

\newcommand{\ddrRegimeROneStartShort}{03-30}

\newcommand{\ddrRegimeRTwoLabel}{per-agent keys}
\newcommand{\ddrRegimeRTwoStart}{2026-05-12}
\newcommand{\ddrRegimeRTwoStartShort}{05-12}

\newcommand{\ddrRegimeRThreeLabel}{autonomous + instrumented}

\newcommand{\ddrRegimeRThreeStartShort}{05-29}

\newcommand{\ddrRegimeRFourLabel}{augmentation-only}

\newcommand{\ddrRegimeRFourStartShort}{07-03}

\newcommand{\ddrRegimeRFiveLabel}{autonomous resumed}
\newcommand{\ddrRegimeRFiveStart}{2026-08-02}

\newcommand{\ddrReviewSplitDays}{41}

\newcommand{\ddrReviewSplitUnknownUsd}{166.05}
\newcommand{\ddrReviewToImplementationRatio}{1.935}

\newcommand{\ddrReviewToImplementationRatioBotHigh}{1.601}

\newcommand{\ddrReviewToImplementationRatioBotLow}{0.9352}

\newcommand{\ddrSnapshotBilledRatioRTwo}{1.527}

\newcommand{\ddrSnapshotBilledRatioRThree}{0.6409}

\newcommand{\ddrSnapshotBilledRatioRFour}{0.5271}

\newcommand{\ddrSnapshotCostByRegimeROne}{256.80}

\newcommand{\ddrSnapshotDays}{151}
\newcommand{\ddrSystemDescriptorsCommit}{87f00643}

\newcommand{\ddrTotalBilled}{961.24}
\newcommand{\ddrTotalInvocations}{1210}
\newcommand{\ddrTotalListPrice}{961.23}
\newcommand{\ddrTotalOutputTokens}{4\,776\,781}

\newcommand{\ddrUnpricedBilledUsd}{0.01}
\newcommand{\ddrWindowEnd}{2026-07-28}
\newcommand{\ddrWindowStart}{2026-02-28}

\newcommand{\unmeasured}{\textit{not measured}}

\begin{document}

\title{Measuring an Autonomous Issue-to-Merge Pipeline in Production:\\
Cost, Autonomy, and What the Instrumentation Missed}

\author{
\IEEEauthorblockN{Věnceslav Chumchal, Jakub Koněrza, Jan Kočí}
\IEEEauthorblockA{\textit{Institute for Nanomaterials, Advanced Technologies and Innovation}\\
\textit{Technical University of Liberec}\\
Liberec, Czech Republic\\
venceslav.chumchal@tul.cz}
}

\maketitle

\begin{abstract}
Published cost figures for agentic software engineering are almost entirely
benchmark-derived: they price generation on tasks with a known-good patch, no
reviewer and no users. We report what an autonomous issue-to-merge pipeline costs
to operate in production, over a five-month window against a live research data
management application, triggered by a human applying a single issue label.
Cost is reported as two figures because it was measured on two bases:
\$\ddrTotalBilled{} billed per API key, plus \$\ddrSnapshotCostByRegimeROne{} for
an earlier period available only as an estimate. Measuring autonomy as whether a
person had to commit before a change could merge --- recovered from pre-squash
histories that squash-on-merge had destroyed --- \ddrAgentOnlyRatePct\% of merged
agent-authored requests needed no human commit. Implementation is
\ddrCoderShareOfBotAttributablePct\% of the cost attributable to agent-authored
requests, so generation is the minority of the bill; review is
\ddrReviewToImplementationRatioBotLow{} to
\ddrReviewToImplementationRatioBotHigh{} times implementation once the cost of
reviewing human-authored work is removed. Escalation predicts intervention:
\ddrEscalatedInterventionRatePct\% of escalated requests needed a human commit
against \ddrPlainInterventionRatePct\% of the rest. We also report a negative
result: the instrumentation designed to answer our reliability questions never
emitted anything. Producer-side instrumentation did not survive the deployment;
observer-side instrumentation did.
\end{abstract}


\section{Introduction}
\label{sec:intro}

Almost everything published about what agentic software engineering costs is
benchmark evidence. Agentless~\cite{agentless} and
AutoCodeRover~\cite{autocoderover} report cost per resolved task on
SWE-bench~\cite{swebench} at well under a dollar, and those are the figures a
practitioner reaches for when estimating what such a system costs to run. They
measure something narrower than that: a task with a known-good patch, no reviewer
to satisfy, and no users to break. What they price is generation.

This paper reports what the rest costs. We instrumented an autonomous
issue-to-merge pipeline running against a live research data management
application --- Spring Boot over PostgreSQL and Elasticsearch, with real users, a
schema with migration history, and a test suite larger than the application
itself. A person applies one label to an issue; triage, implementation, parallel
review and test jobs, and bounded self-correcting repair loops run without further
intervention, escalating to a human when a loop exhausts its cap.

The observation window is five months, of which roughly three carried autonomous
production: the pipeline did not exist for the first month, and autonomous
implementation stopped for the last while review and documentation agents kept
running on human-authored work. We report per regime rather than averaging across
a window that is not homogeneous (Section~\ref{sec:method:regimes}).

\subsection{Contributions}

\begin{enumerate}
\item \textbf{A deployment cost dataset with real reviewers and real users}, over
\ddrSnapshotDays{} days against a production codebase: single-digit to low
double-digit dollars per merged change, inclusive of review, testing and
documentation. Cost is stated as two figures and never as one ---
\$\ddrTotalBilled{} billed for the period per-agent keys existed, plus
\$\ddrSnapshotCostByRegimeROne{} for the earlier period available only as an
estimate --- because their sum would mix a measurement with an estimate.

\item \textbf{Generation is the minority of the bill}, at
\ddrCoderShareOfBotAttributablePct\% of agent-attributable cost, so a cost model
pricing generation alone understates the running cost of an autonomous pipeline in
any repository that requires review. \textbf{And per-key cost attribution
overstates review by up to twofold unless the population each key serves is
declared}: the review job also runs on human-authored requests, and nothing in a
billing export says so. Correcting for it moves review from
\ddrReviewToImplementationRatio{} times implementation to a range spanning 1.0,
and documentation synchronisation to the same order as implementation.

\item \textbf{Autonomy measured as whether a person had to commit}, rather than as
whether a request eventually merged: \ddrAgentOnlyRatePct\% of merged
agent-authored requests needed no human commit, and intervention fell from
\ddrPreMergeInterventionRateByRegimeROnePct\% to
\ddrPreMergeInterventionRateByRegimeRThreePct\% over three regimes. Obtaining it
required recovering pre-squash commit histories that squash-on-merge had
destroyed, since a squashed repository reports perfect agent autonomy as an
artifact.

\item \textbf{Escalation labels are a high-precision detector of human
intervention}: \ddrEscalationInterventionPrecisionPct\% precision at
\ddrEscalationInterventionRecallPct\% recall. Escalated requests mostly merged, so a
deployment reading only outcomes concludes the loop cost nothing; and the label
must be counted by occurrence, not by final state.
\end{enumerate}

Alongside these we report two negative results. The post-merge defect rate is
\emph{not measurable} from this deployment, and we publish only an audited lower
bound (Section~\ref{sec:results:defects}). And \textbf{producer-side
instrumentation failed while observer-side instrumentation survived}: everything
that required an agent or an operator to emit something produced nothing over five
months, and every figure here comes from what the forge and the biller record
regardless. We think this is the most transferable finding in the paper.

One further result was not something we set out to measure. \emph{None} of the
agent-authored requests that closed without merging closed because the
implementation was wrong (Section~\ref{sec:results:closed}). Every one traces to
stale or unvalidated pipeline state, so the failures worth engineering against are
failures of coordination between changes rather than of code generation within
one.

\section{Related Work}
\label{sec:related}

\subsection{Mined studies of agent-authored pull requests}

Benchmark-evaluated systems~\cite{agentless,autocoderover,swebench} price generation
(Section~\ref{sec:intro}). A large observational literature instead characterises
agent-authored pull requests by mining public forges. AIDev~\cite{aidev} is its
reference dataset --- 932\,791 such requests across 116\,211 repositories and five
commercial agents --- and studies built on it report that task type dominates
acceptance~\cite{task-stratified}, that duplicate and unwanted work recur as
rejection causes~\cite{where-agents-fail}, and that security-related requests draw
an order of magnitude more review latency~\cite{security-teammates}.

Two of these results bear on ours directly. Peralta et al.~\cite{why-merged-rejected}
find that 15.4\% of \emph{merged} agentic requests required explicit reviewer
involvement, against the \ddrPreMergeHumanInterventionRatePct\% we measure
(Section~\ref{sec:results:autonomy}); the gap is what one would expect between
single attempts across many repositories and a bounded repair loop in one. And only
35.7\% of the rejected requests they study reflected clear agent failure, so
outcome-based measures overstate agent error --- the objection we raise against our
own merge rate (Section~\ref{sec:results:closed}).

What mined forge data cannot supply is the axis this paper reports on. It carries no
billing record, so cost per merged change is not derivable from it at any scale.
Conversely it has the external validity we lack; the two kinds of study are
complements.

\subsection{Deployed AI review at scale}

The closest published deployments are review-only. DoorDash reports an AI reviewer
operating at the order of 10\,000 pull requests per week across 56
repositories~\cite{doordash-reviewer}, and the lesson they emphasise is restraint:
precision governs whether engineers listen at all. A second report describes their
staged architecture --- a cheap scout flags candidates, deeper reviewers drop the
claims that do not survive scrutiny --- and measures recall and cost per pull
request against a single-pass baseline~\cite{doordash-dashbench}.
\emph{Refute or promote}~\cite{refute-or-promote} formalises the same idea for
security defect discovery, with adversarial agents at each promotion gate; its most
transferable observation is that ten reviewers unanimously endorsed a false
positive that only a single executable test killed.

Ours is a different configuration: autonomous production --- issue to merge-ready,
implementation included --- at small scale. It is far less reported, and it is the
one in which review cost can be compared against implementation cost at all,
because both are paid for in the same system.

\subsection{Agent architecture and gating}

Open SWE~\cite{openswe} runs a manager, a planner and a programmer in sequence,
making planning an explicit stage. Section~\ref{sec:discussion} gives empirical
cases for that separation: failures between units of work, where no per-request
gate can reach them.

DiSorbo and Ju~\cite{escalation-calibration} model the choice between acting and
escalating as calibrated uncertainty across five non-software domains, and find
that models apply \emph{inconsistent} thresholds to it --- which makes a bounded
loop with a fixed cap (Section~\ref{sec:system}) a reasonable engineering response.
On the input side, Sayagh~\cite{issue-quality-signals} predicts whether an
agent-attempted issue yields a merged pull request, finding that issues referencing
external dependencies fare worse --- anticipating the dependency-ordering failure
we report.

GitHub's cloud coding agent~\cite{copilot-coding-agent},
OpenHands~\cite{openhands} and GitLab Duo~\cite{gitlab-duo} package
issue-to-pull-request automation as products. Our deployment did without one,
running on stock forge CI and issue labels; we claim only that a dedicated agent
platform is not \emph{required}, not that platforms are unhelpful.

\section{System Under Study}
\label{sec:system}

The pipeline is the context of the measurement, not its contribution; both it and
the application ship as artifacts, so this section characterises them and leaves
the enumeration to the code.

\subsection{The subject application}

The codebase is a research data management application serving a materials
research institute: Spring Boot and Java over PostgreSQL, with Elasticsearch for
search, deployed and used by researchers to register instruments, experiments and
datasets. Its test code outweighs the application code it covers, so a merged
change lands in a codebase with real users and a test suite that will reject it ---
which is what makes the cost of review in Section~\ref{sec:results:roles}
meaningful rather than an artifact of a permissive repository.

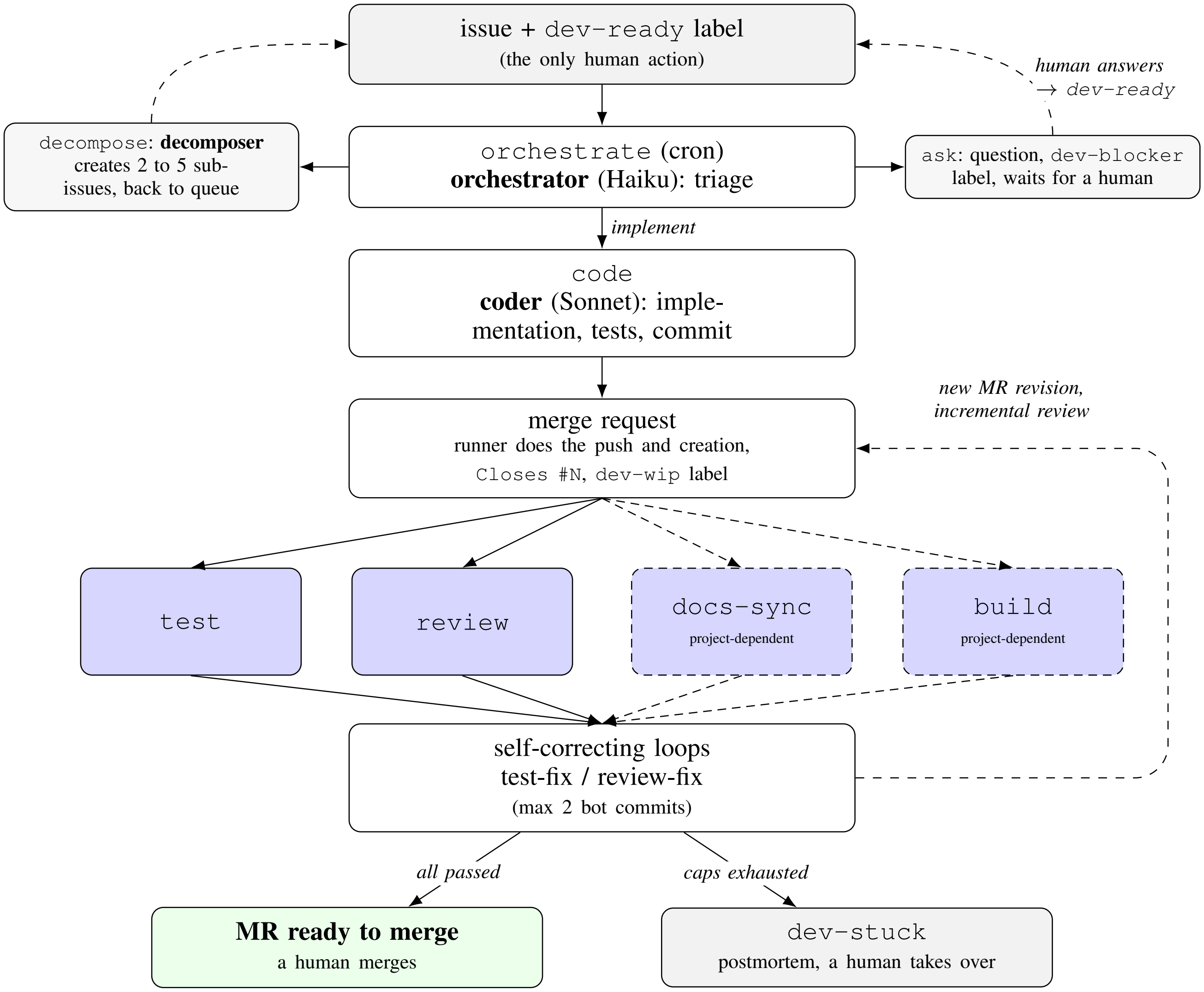
\begin{figure*}[t]
  \centering
  \resizebox{\textwidth}{!}{\begin{tikzpicture}[
  show background rectangle,
  background rectangle/.style={fill=white},
  inner frame sep=10pt,
  node distance=5mm and 6mm, >=Latex,
  box/.style={rectangle, rounded corners, draw, fill=white, align=center,
              inner sep=5pt, font=\small, text width=58mm},
  side/.style={rectangle, rounded corners, draw, align=center,
               inner sep=4pt, font=\scriptsize, text width=33mm, fill=black!3},
  pjob/.style={rectangle, rounded corners, draw, fill=blue!16, align=center,
               inner sep=4pt, minimum height=13mm, font=\small, text width=24mm},
  lbl/.style={font=\scriptsize\itshape, fill=white, inner sep=1pt}]

  \node[box, fill=black!5] (ready) {issue + \texttt{dev-ready} label\\{\scriptsize (the only human action)}};
  \node[box, below=of ready] (orch) {\texttt{orchestrate} (cron)\\\textbf{orchestrator} (Haiku): triage};
  \node[box, below=of orch] (code) {\texttt{code}\\\textbf{coder} (Sonnet): implementation, tests, commit};
  \node[box, below=of code] (mr) {merge request\\{\scriptsize runner does the push and creation,\\\texttt{Closes \#N}, \texttt{dev-wip} label}};
  \node[pjob] (jtest) at ($(mr.south)+(-50mm,-15mm)$) {\texttt{test}};
  \node[pjob] (jrev) at ($(mr.south)+(-17mm,-15mm)$) {\texttt{review}};
  \node[pjob, densely dashed] (jdocs) at ($(mr.south)+(17mm,-15mm)$)
        {\texttt{docs-sync}\\{\tiny project-dependent}};
  \node[pjob, densely dashed] (jbuild) at ($(mr.south)+(50mm,-15mm)$)
        {\texttt{build}\\{\tiny project-dependent}};
  \node[box] (fix) at ($(mr.south)+(0,-34mm)$)
        {self-correcting loops\\test-fix / review-fix\\{\scriptsize (max 2 bot commits)}};
  \node[box, fill=green!8, text width=44mm] (ok) at ($(fix.south)+(-31mm,-14mm)$)
        {\textbf{MR ready to merge}\\{\scriptsize a human merges}};
  \node[box, fill=black!5, text width=44mm] (stuck) at ($(fix.south)+(31mm,-14mm)$)
        {\texttt{dev-stuck}\\{\scriptsize postmortem, a human takes over}};

  \node[side, right=of orch] (ask) {\texttt{ask}: question, \texttt{dev-blocker} label, waits for a human};
  \node[side, left=of orch] (dec) {\texttt{decompose}: \textbf{decomposer} creates 2 to 5 sub-issues, back to queue};

  \draw[->] (ready)--(orch);
  \draw[->] (orch)--(code) node[midway, right=2pt, lbl]{implement};
  \draw[->] (orch)--(ask);
  \draw[->] (orch)--(dec);
  \draw[->, dashed] (dec.north) to[out=90, in=180] (ready.west);
  \draw[->, dashed] (ask.north) to[out=90, in=0]
        node[pos=0.3, right=2pt, lbl, align=left]{human answers\\$\rightarrow$ \texttt{dev-ready}} (ready.east);
  \draw[->] (code)--(mr);
  \draw[->] (mr.south) -- (jtest.north);
  \draw[->] (mr.south) -- (jrev.north);
  \draw[->, densely dashed] (mr.south) -- (jdocs.north);
  \draw[->, densely dashed] (mr.south) -- (jbuild.north);
  \draw[->] (jtest.south) -- (fix.north);
  \draw[->] (jrev.south) -- (fix.north);
  \draw[->, densely dashed] (jdocs.south) -- (fix.north);
  \draw[->, densely dashed] (jbuild.south) -- (fix.north);
  \draw[->, dashed, rounded corners=4mm] (fix.east) -- ++(38mm,0) |- (mr.east);
  \node[lbl, align=center] at ($(mr.east)+(19mm,6mm)$)
        {new MR revision,\\incremental review};
  \draw[->] (fix)--(ok) node[pos=0.55, lbl]{all passed};
  \draw[->] (fix)--(stuck) node[pos=0.55, lbl]{caps exhausted};
\end{tikzpicture}}
  \caption{The issue-to-merge cycle. One human action starts it --- applying
  \texttt{dev-ready} to an issue --- after which triage, implementation, the
  parallel review and test jobs, and the bounded self-correcting loops run without
  intervention. Dashed jobs are project-dependent. The loops are capped at two
  consecutive agent commits; exhausting the cap applies \texttt{dev-stuck} and
  hands the request to a person, which
  Section~\ref{sec:results:escalation} shows is not the same as failure.}
  \label{fig:cycle}
\end{figure*}

\subsection{The issue-to-merge cycle}

Figure~\ref{fig:cycle} shows the cycle, and a person starts it with a single
action: applying the \texttt{dev-ready} label to an issue. A nightly orchestrator
then triages every labelled issue --- decomposing ones too large for a single
implementation session into a dependency-ordered chain of children, asking about
underspecified ones rather than attempting them --- after which an implementation
agent works the issue on its own branch, and review, test and
documentation-synchronisation jobs run in parallel on the resulting request.

Repair is a bounded loop rather than an open one: a repair agent commits a fix and
the jobs re-run, but at most two consecutive agent commits are permitted, after
which \texttt{dev-stuck} hands the request to a person. The bound exists so a
failing loop costs a known amount instead of an unknown one, and
Section~\ref{sec:results:escalation} reports what escalation actually predicts.

Decomposer children inherit \texttt{dev-ready}, and a poll promotes
\texttt{dev-blocked} issues once their prerequisites merge. The label is the whole
of the dispatch state: the pipeline holds no model of the world beyond issue labels
and merge-request state.

\subsection{Agents, models, and cost attribution}

The deployment runs \ddrAgentCount{} agent definitions, each assigned a model by
role; the intent was a small model for triage and a larger one for work, and
Section~\ref{sec:results:roles} reports what the billing shows instead.

Cost is attributed per API key rather than per agent, which is why
Section~\ref{sec:results:roles} lists eleven roles against \ddrAgentCount{}
agents: the four review specialists share one reviewer key, three keys are
job-level rather than agent-level, and four agents bill under no separate key of
their own. Nothing here is a dedicated agent platform: the pipeline is stock forge
CI, issue labels and shell, with no orchestration service or agent runtime. Its
sizes are counted in the artifact from a pinned commit
(\texttt{\ddrSystemDescriptorsCommit}), describing the system as it stood in the
window.

\section{Method}
\label{sec:method}

This section states what was measured, from which source, and where a figure is
absent rather than zero --- the dataset contains both, and conflating them was the
most persistent error made while building the analysis.

\subsection{Analysis window and its deliberate freezing}
\label{sec:method:window}

All figures cover \ddrWindowStart{} to \ddrWindowEnd{} --- \ddrSnapshotDays{}
daily aggregates. The window is \emph{frozen in code}, not derived from whatever
data is present: the nightly aggregator continues to run, and a window that
followed it would move published figures whenever someone refreshed a checkout.

\subsection{Instrumentation regimes}
\label{sec:method:regimes}

The window is not homogeneous, and no figure should be averaged across it. The
pipeline did not exist for the first month, cost attribution arrived in stages,
and autonomous production stopped partway through. We therefore partition the
window into regimes and report per regime throughout.

\begin{table}[t]
\caption{Instrumentation regimes, all 2026. Boundaries are derived from the data,
not chosen: \ddrRegimeRFourLabel{} begins the day implementation billing reaches
exactly \$0.00 and never resumes. Each regime runs to the day before the next
begins; \ddrRegimeRFourLabel{} runs to the window's end. MRs counts
agent-authored merge requests.}
\label{tab:regimes}
\centering
\footnotesize
\setlength{\tabcolsep}{4pt}
\begin{tabular}{@{}llrrr@{}}
\toprule
& From & Days & Billed & MRs \\
\midrule
R0 \ddrRegimeRZeroLabel   & \ddrRegimeRZeroStartShort  & \ddrDaysByRegimeRZero  & --- & \ddrBotMrsByRegimeRZero \\
R1 \ddrRegimeROneLabel    & \ddrRegimeROneStartShort   & \ddrDaysByRegimeROne   & --- & \ddrBotMrsByRegimeROne \\
R2 \ddrRegimeRTwoLabel    & \ddrRegimeRTwoStartShort   & \ddrDaysByRegimeRTwo   & \$\ddrBilledByRegimeRTwo & \ddrBotMrsByRegimeRTwo \\
R3 \ddrRegimeRThreeLabel  & \ddrRegimeRThreeStartShort & \ddrDaysByRegimeRThree & \$\ddrBilledByRegimeRThree & \ddrBotMrsByRegimeRThree \\
R4 \ddrRegimeRFourLabel   & \ddrRegimeRFourStartShort  & \ddrDaysByRegimeRFour  & \$\ddrBilledByRegimeRFour & \ddrBotMrsByRegimeRFour \\
\bottomrule
\end{tabular}
\end{table}

A sixth regime, R5 (\ddrRegimeRFiveLabel, from \ddrRegimeRFiveStart), is declared
because autonomous production resumed after the window closed; it carries no
figures.

\subsection{A zero is not a gap, and a gap is not a zero}
\label{sec:method:absence}

This rule is the spine of the analysis, enforced by tests rather than convention.
R4's \$0.00 implementation spend is a \emph{measurement}: the billing export
covers those days and the implementation agent never fired. R0's and R1's billed
cost is a \emph{gap}: the export does not reach back before per-agent keys
existed, so the value is null. The two are encoded differently, never averaged
together, and no derived quantity imputes across them --- cost per merge request
is reported for R2 and R3 only, because R1 has no billed cost to divide.

Stating the invariant in prose did not enforce it: four violations reached working
code --- a blank list price read as \$0.00, an empty audit file read as a 0\,\%
defect rate, an absent denominator read as a 0\,\% merge rate, and days missing
from an export read as interpolated spend. Section~\ref{sec:threats} reports them
as a validity finding.

\subsection{Cost: two sources, used for different purposes}
\label{sec:method:cost}

\textbf{Billed cost} comes from the provider's console export --- cost per API key
per day, covering \ddrRegimeRTwoStart{} to the window's end, the period in which
per-agent keys existed. It is authoritative for magnitude and for role
attribution, and equals list price on every priced line item; the
\$\ddrTotalBilled{} total against \$\ddrTotalListPrice{} of list price differs only
by one item of \$\ddrUnpricedBilledUsd{} whose list price is blank, not zero.

\textbf{Snapshot-derived cost} is the sum of per-invocation costs recorded by a
wrapper around each agent call. It is used for \emph{structure} only --- which
agent ran when, per-invocation distributions, timing --- and never as a cost. Its
ratio to billed cost is not a stable offset:
\ddrSnapshotBilledRatioRTwo{} in R2, \ddrSnapshotBilledRatioRThree{} in R3, and
\ddrSnapshotBilledRatioRFour{} in R4, over-reporting in one regime and
under-reporting by nearly half in another. Consequently the whole-deployment cost
is stated as \emph{two figures}: \$\ddrTotalBilled{} billed, plus
\$\ddrSnapshotCostByRegimeROne{} for R1 available only as a snapshot-derived
estimate. Their sum would mix a measurement with an estimate whose error is
unbounded in direction, and the analysis pipeline refuses to emit it.

\subsection{Whose merge requests a cost figure covers}
\label{sec:method:population}

Cost is billed per API key, and a key's population is whatever its CI rule fires
on. The review and documentation-synchronisation jobs run on every non-draft
request targeting the mainline branch, human-authored and agent-authored alike;
the implementation and repair jobs require the autonomy label and therefore see
agent-authored requests only. The review key's billed cost consequently spans
\ddrBotMrsTotal{} agent requests \emph{and} \ddrHumanMrsTotal{} human ones, while
the implementation key's spans only the former.

Dividing one key's cost by the other compares a two-population numerator with a
one-population denominator: the naive quotient is \ddrReviewToImplementationRatio,
and this paper never cites it uncorrected. Two estimators of the agent share of
review cost disagree for a reason worth stating rather than averaging away.
Request-share proration assumes review cost is uniform per request; it is not,
because each repair-loop push re-reviews the same request, so it
\emph{understates} the agent share. The wrapper around each agent call records
which requests it reviewed, measuring the share directly --- but only over
\ddrReviewSplitDays{} days, with \$\ddrReviewSplitUnknownUsd{} of review cost in
that span attributed to neither party. We use only the \emph{proportion} it
records, which assumes the wrapper misses agent- and human-authored requests at the
same rate. Both estimators are reported as the ends of a range.

A CI rule is therefore part of the measurement instrument: per-key cost attribution
inherits its population silently. A deployment measured this way should declare,
per key, which requests can bill against it before dividing one key's cost by
another's.

\subsection{Reliability: observer-side, by necessity}
\label{sec:method:reliability}

The pipeline was designed to emit a structured event stream ---
orchestrator decisions, review rounds, applied findings, escalation
categories --- and every reliability figure was to be derived from it.
\textbf{The emitters were specified but never implemented}, so those metrics are
structural zeros, not observations. Reliability is instead reconstructed from data
the forge produces whether or not the agents cooperate: merge-request author,
state, label history, and commit authorship.

Capture coverage is uneven in a way that must be stated with any structural
figure. Per-invocation records exist for \ddrInvocationRecordDays{} of the
window's \ddrSnapshotDays{} days --- essentially the days the nightly collector
ran --- while \ddrOutputTokenDays{} days carry a day-level token total
reconstructed by backfill. \textbf{The two are different denominators}, and we
report each with its own coverage rather than joining them. Automated nightly
collection ran for only 21 days before its schedule was deactivated; every other
day is backfill reconstructed from CI artifacts and request metadata.

\subsection{Autonomy: pre-merge human intervention}
\label{sec:method:autonomy}

Our measure of autonomy is whether a person had to commit on a branch before it
could merge. For each merged bot-authored merge request we count its commits by
author class; one with no human-authored commit is \emph{agent-only}.

We prefer this to the merge rate (\ddrBotMergeRatePct\%): whether a human had to
type is a claim about autonomy; whether the request eventually merged is not.

\subsubsection{Squash-on-merge destroys the evidence}

The measure cannot be taken from the repository. Squashing was enabled for most of
the window, so each branch became a single agent-authored commit and its real
history was deleted: the great majority of the window's
\ddrPreSquashCommitsTotal{} pre-squash commits are reachable from no branch, and a
fresh clone contains almost none of them. One request appears as a single agent
commit while its recorded history holds eleven, nine of them a person's. A squashed
repository thus reports perfect autonomy as an artifact. We recovered the histories
from the merge-request commit lists the forge retains after a branch is gone.

\subsubsection{Author classification}

Six agent identities appear, not one: four are the implementation job's committer
configuration drifting between CI image revisions. Treating them as people
classified seven requests as human-touched, so the classification is asserted by
test --- misreading a person as an agent would understate intervention, the
direction that flatters the result. Merge commits refreshing a branch from the
mainline count as neither agent nor human work; exactly one request turns on this
choice, so both figures are reported (Section~\ref{sec:results:autonomy}).

\subsection{Post-merge defects: an audit, not a query}
\label{sec:method:defects}

A commit convention was specified to make post-merge defects countable. It was
never used. The repository contains \emph{no linkage of any kind} between a merged
bot request and a later repair: no convention commits, no bare reverts, and no
commit message referencing a request number.

We therefore audit rather than query. For each merged bot request the pipeline asks
whether a corrective-sounding commit touched the same \emph{production} files
within seven days, flagging a minority, and a human adjudicates each flagged
request; coverage is \ddrPostMergeDefectAuditCoverage{} of merged bot requests. The
result is a \emph{lower bound}, never a rate, enforced structurally: a verdicts file
must declare its basis, and this one declares \texttt{\ddrPostMergeDefectBasis}, so
the rate macro renders as unmeasured by construction.

\subsection{Reproducibility}
\label{sec:method:repro}

Every statistic in this paper is generated. The analysis package emits one LaTeX
macro per scalar, and the manuscript cites macros rather than numbers, so moving
the window updates the text. A check in the build fails if a section hardcodes a
figure for which a macro exists.

\section{Results}
\label{sec:results}

\subsection{RQ1: What does an autonomously merged change cost?}
\label{sec:results:cost}

Over the window the pipeline recorded \ddrTotalInvocations{} agent invocations on
the \ddrInvocationRecordDays{} days that carry per-invocation records, and
\ddrTotalOutputTokens{} output tokens across the \ddrOutputTokenDays{} days that
carry a token total --- different denominators, not one producing the other
(Section~\ref{sec:method:reliability}).

Cost per merged agent request is reported two ways, because the obvious
computation is wrong in a way worth showing. Dividing a regime's entire billed
cost by its merged agent requests gives \$\ddrCostPerBotMrByRegimeRTwo{} in R2
and \$\ddrCostPerBotMrByRegimeRThree{} in R3 --- but that charges agent requests
for reviewing and documenting human-authored ones, and for scheduled jobs that
answer to no request at all. Restricting each key's cost to the population it can
actually bill against (Section~\ref{sec:method:population}) gives
\$\ddrCostPerBotMrBotAttributableByRegimeRTwo{} and
\$\ddrCostPerBotMrBotAttributableByRegimeRThree{}. The corrected figures are the
ones we cite. R1 has no per-request cost either way: the export does not reach it,
and we decline to substitute the snapshot estimate. A single-digit to low
double-digit dollar cost per merged change, inclusive of review, testing and
documentation, is an order of magnitude above benchmark cost-per-task, and
Section~\ref{sec:results:roles} shows why.

\textbf{The comparison group.} \ddrHumanMrsTotal{} human-authored requests were
opened in the same window, against \ddrBotMrsTotal{} agent-authored ones; agent
requests were \ddrBotMrShareByRegimeRThreePct\% of all requests in the final
autonomous regime and a minority across the window. We report this as a
denominator, not as a productivity comparison: no effort figure exists for the
human requests, because agents bill an API and people did not.

\subsection{RQ5: How is cost distributed across roles?}
\label{sec:results:roles}

\begin{table}[t]
\caption{Billed cost by agent role, with the population each role's API key can
bill against: \emph{agent} keys fire only on agent-authored requests,
\emph{all} keys on every non-draft request targeting the mainline, and
\emph{sched.} keys on a pipeline schedule rather than on any request
(Section~\ref{sec:method:population}). A ratio across two populations is not a
ratio.}
\label{tab:cost-by-role}
\centering
\small
\begin{tabular}{@{}lrl@{}}
\toprule
Role & Billed & Population \\
\midrule
Reviewer                  & \$\ddrCostByKeyREVIEWER & all \\
Documentation sync        & \$\ddrCostByKeyDOCSSYNC & all \\
Implementation            & \$\ddrCostByKeyCODER & agent \\
Test repair               & \$\ddrCostByKeyTESTFIX & agent \\
Rebase maintenance        & \$\ddrCostByKeySTALEREBASE & sched. \\
Documentation repair      & \$\ddrCostByKeyDOCSFIX & agent \\
Review-finding repair     & \$\ddrCostByKeyREVIEWFIX & agent \\
Codebase audit            & \$\ddrCostByKeyCODEBASEAUDITOR & sched. \\
Agent-definition review   & \$\ddrCostByKeyAGENTARCHITECT & sched. \\
End-to-end test generation & \$\ddrCostByKeyETwoETESTGEN & sched. \\
Orchestration             & \$\ddrCostByKeyORCHESTRATOR & sched. \\
\bottomrule
\end{tabular}
\end{table}

\textbf{Generation is the minority of the bill.} Implementation accounts for
\ddrCoderShareOfBotAttributablePct\% of the
\$\ddrBotAttributableCostTotal{} attributable to agent-authored requests. This
result does not depend on the estimator: the implementation key bills against agent
requests only, so its cost needs no correction, and it is a minority under every
correction we can apply to the rest. A cost model that prices generation alone
understates the running cost by roughly a factor of three. An enterprise study
reaches a consistent picture from throughput rather than billing: under a mandate
to double merged pull requests, per-reviewer load roughly doubled while automated
review overtook human review~\cite{faster-than-review}.

\textbf{Review is comparable to implementation, not double it.} Reviewing and
repairing review findings together cost between
\ddrReviewToImplementationRatioBotLow{} and
\ddrReviewToImplementationRatioBotHigh{} times implementation, against an
uncorrected \ddrReviewToImplementationRatio{} that charges agent-authored work for
reviewing human work (Section~\ref{sec:method:population}). The corrected range
spans 1.0: this deployment cannot settle which of the two is larger, only that
they are the same order of magnitude.

\textbf{Documentation synchronisation is a first-order cost centre.} It costs
between \ddrDocsSyncToImplementationRatioBotLow{} and
\ddrDocsSyncToImplementationRatioBotHigh{} times implementation. Its key also
bills on human-authored requests and its lower bound falls below implementation, so
we claim only that keeping documentation in step with autonomous change costs the
same order as writing the code. Orchestration, by contrast, bills
\$\ddrCostByKeyORCHESTRATOR{} in total: gating is essentially free.

\textbf{The augmentation-only regime is a natural experiment, not a gap.} For
\ddrDaysByRegimeRFour{} days the pipeline ran with zero autonomous production ---
agents reviewing and documenting human-authored work only. Implementation billed
exactly \$0.00, a measurement rather than a gap, and review plus documentation
account for substantially all spend, isolating the cost of agentic
\emph{augmentation} from agentic \emph{production} without attribution modelling.
(The review-finding repair key bills \$\ddrCostByKeyAndRegimeRFourREVIEWFIX{} here,
for an R3 request whose repair jobs ran after the boundary: billing is assigned by
posting day, requests by creation day.)

\textbf{Model mix drifted from the design.} The system documents a
cheap-model-by-default assignment; measured spend puts the most expensive model
family at \ddrOpusShareOfBilledPct\% of billed cost, under nearly every role.

\subsection{RQ2: How much merged work required no human implementation?}
\label{sec:results:autonomy}

Of \ddrMergedBotMrsAudited{} merged bot-authored requests,
\ddrMrsAgentOnly{} (\ddrAgentOnlyRatePct\%) required no human commit on the branch
and \ddrMrsNeededHumanCommit{} (\ddrPreMergeHumanInterventionRatePct\%) required at
least one. Counting a human-authored merge commit as intervention moves the figure
to \ddrPreMergeHumanInterventionRateInclMergesPct\%, a difference of one request; we
report both rather than choose.

At the commit level, \ddrPreSquashCommitsAgent{} pre-squash commits were authored
by an agent and \ddrPreSquashCommitsHuman{} by a person, a human share of
\ddrHumanCommitShareOfAuthoredPct\% of authored commits.

\begin{table}[t]
\caption{Intervention rate by regime. The trend is reported without a
significance claim: the denominators are unequal and the mechanism is confounded
(Section~\ref{sec:threats}).}
\label{tab:autonomy-by-regime}
\centering
\small
\begin{tabular}{@{}llrr@{}}
\toprule
& Regime & Merged & Needed a human \\
\midrule
R1 & \ddrRegimeROneLabel   & \ddrMergedBotMrsByRegimeROne   & \ddrPreMergeInterventionRateByRegimeROnePct\% \\
R2 & \ddrRegimeRTwoLabel   & \ddrMergedBotMrsByRegimeRTwo   & \ddrPreMergeInterventionRateByRegimeRTwoPct\% \\
R3 & \ddrRegimeRThreeLabel & \ddrMergedBotMrsByRegimeRThree & \ddrPreMergeInterventionRateByRegimeRThreePct\% \\
\bottomrule
\end{tabular}
\end{table}

Intervention falls from \ddrPreMergeInterventionRateByRegimeROnePct\% in R1 to
\ddrPreMergeInterventionRateByRegimeRThreePct\% in R3
(Table~\ref{tab:autonomy-by-regime}) --- roughly a halving. R2's denominator is
small, so we read the R1-to-R3 contrast rather than three independent points.

\subsection{RQ3: Does escalation predict failure?}
\label{sec:results:escalation}

\textbf{It predicts intervention, which is what this paper means by failure.}
\ddrEscalatedTotal{} of \ddrBotMrsTotal{} agent requests
(\ddrEscalationRatePct\%) were labelled as stuck by the bounded
self-correcting loop, and \ddrEscalatedThenMerged{} of those
(\ddrEscalatedMergeRatePct\%) merged. Stopping there would answer that escalation
is not failure --- but on the merge rate, which Section~\ref{sec:method:autonomy}
rejects as a measure of autonomy. Asked whether a person had to commit, the answer
inverts.

\begin{table}[t]
\caption{Escalation against pre-merge human intervention, over merged
agent-authored requests. Escalated requests merged, but they merged because a
person committed.}
\label{tab:escalation-crosstab}
\centering
\small
\begin{tabular}{@{}lrrr@{}}
\toprule
& Merged & Needed a human & Rate \\
\midrule
Escalated     & \ddrEscalatedMerged & \ddrEscalatedMergedNeededHuman & \ddrEscalatedInterventionRatePct\% \\
Not escalated & \ddrPlainMerged     & \ddrPlainMergedNeededHuman     & \ddrPlainInterventionRatePct\% \\
\bottomrule
\end{tabular}
\end{table}

As a detector of human intervention (Table~\ref{tab:escalation-crosstab}) the
label has precision \ddrEscalationInterventionPrecisionPct\% and recall
\ddrEscalationInterventionRecallPct\%. The bounded loop is validated not because
escalation is harmless but because it is \emph{informative}: it fires on most of
the requests a person had to rescue, and rarely on the ones nobody touched.
\ddrHumanCommitAfterStuck{} of the \ddrEscalatedMergedNeededHuman{} have their human
commit timestamped after the label was applied; for the remainder a person was
already committing before the loop gave up. We therefore claim a strong
association throughout and a causal reading only where the ordering establishes
one.

\textbf{The label counts occurrence, and final state undercounts it.}
\ddrEscalatedTotal{} requests were ever labelled stuck, but only
\ddrEscalatedTotalBySnapshot{} still carried the label when last observed --- the
figure a deployment gets for free from a label query, short by nearly a third.
Ours is recoverable only because the forge retains timestamped label events.

\subsection{Why the unmerged requests were closed}
\label{sec:results:closed}

\ddrBotMrsClosed{} bot requests closed without merging. We read every one, and the
result is the opposite of what a merge rate implies: \textbf{not one was closed
because the agent's implementation was wrong.}

\begin{table}[t]
\caption{Every closed-unmerged bot request, by cause. All trace to pipeline input
or coordination state; none to code quality.}
\label{tab:closed}
\centering
\small
\begin{tabular}{@{}lrr@{}}
\toprule
Cause & Requests & Invocations \\
\midrule
Duplicate work, already delivered & \ddrClosedMrsByCauseDuplicateWork & \ddrClosedInvocationsByCauseDuplicateWork \\
Dependency ordering              & \ddrClosedMrsByCauseDependencyOrdering & \ddrClosedInvocationsByCauseDependencyOrdering \\
Escalated, then abandoned        & \ddrClosedMrsByCauseEscalation & \ddrClosedInvocationsByCauseEscalation \\
\midrule
Total classified                 & \ddrClosedMrsClassified & \\
\bottomrule
\end{tabular}
\end{table}

\textbf{The merge rate therefore understates implementation success.}
\ddrClosedMrsByCauseDuplicateWork{} implemented work already delivered, and
\ddrClosedMrsByCauseDependencyOrdering{} were correct changes dispatched before
their prerequisites existed. Exactly \ddrClosedMrsByCauseEscalation{} closed after
the repair loop gave up --- the only one attributable to the agent's own work.

Waste is reported as effort rather than money, because attributing \emph{cost}
would need the snapshot-derived figure this paper forbids as a cost
(Section~\ref{sec:method:cost}). The duplicates consumed
\ddrClosedInvocationsByCauseDuplicateWork{} invocations and
\ddrClosedMrSideInvocationsByCauseDuplicateWork{} on the merge-request side --- a
measured zero: they closed before any review ran. The dependency-ordering requests
went through the full review machinery first:
\ddrClosedMrSideInvocationsByCauseDependencyOrdering{} of their
\ddrClosedInvocationsByCauseDependencyOrdering{} invocations were spent reviewing
and test-repairing changes that ordering had already doomed.

\subsection{RQ4: The post-merge defect rate is not measurable}
\label{sec:results:defects}

We report a bounded negative. The commit convention specified to make defects
countable was never used, and no linkage of any kind exists between a merged
request and a later repair (Section~\ref{sec:method:defects}). Adjudication of all
\ddrMergedBotMrsAudited{} merged requests confirms \ddrPostMergeDefectsTotal{}
defects, published as a \emph{lower bound} of
\ddrPostMergeDefectLowerBoundPct\% on basis \texttt{\ddrPostMergeDefectBasis}.
The rate proper is \unmeasured{} and the analysis pipeline emits it as such.

The bound errs in both directions. Recall is unknown: a defect never noticed,
fixed weeks later, or repaired in a commit not phrased as a repair is invisible to
the proxy. Precision is visibly imperfect: several flagged follow-ups merely touched
the same file, and widening the window to thirty days flags well over half the
corpus.

The \ddrPostMergeDefectsTotal{} defects are also fewer independent events than
they appear: they resolve to \ddrPostMergeDefectIncidents{} distinct root causes,
because \ddrMetadataClusterMrs{} of them are one chain --- a redesign of how
metadata schemas are seeded, then adopted across three entity types. That chain
is where the two measures disagree most informatively. Its foundational request
merged fully autonomously, with no human commit and a clean review, and it is
still an adjudicated defect; the requests built on top of it then needed
\ddrMetadataClusterCommitsHuman{} human commits between them. Zero pre-merge
intervention did not mean zero cost, only cost arriving downstream, and no
per-request gate could have seen it because the fault lay between requests rather
than inside any one.

\subsection{What the instrumentation missed}
\label{sec:results:instrumentation}

The clearest result of this deployment is a pattern:
\textbf{producer-side instrumentation failed while observer-side instrumentation
survived.} Everything requiring the agents or their operators to emit, record or remember
something produced nothing. The structured event stream was specified and never
implemented, so orchestration decisions, review rounds and escalation categories
are empty on every recorded day. The defect-linkage commit convention was
documented and never used, so the defect rate is unmeasurable. Per-invocation cost
capture was implemented but diverges from billed cost by an unstable factor, so it
cannot be used as cost.

Everything derived from what the forge and the biller record regardless survived:
request authorship and state, label history, commit authorship, and billed cost
per key per day. Every figure in this paper rests on the second category.

Even that record decays. Automated collection was silently switched off after 21
days and unnoticed for weeks, because nothing watched the watcher. Squash-on-merge
destroyed the pre-squash history the autonomy measure needs. And five of the issues
behind Section~\ref{sec:results:closed}'s duplicate-work class were since deleted
from the tracker; their evidence survives only in a daily snapshot. Evidence about
an autonomous pipeline decays faster than the interval between running it and
writing about it, so the committed artifact is, for part of this paper, the only
extant record.

\section{Discussion}
\label{sec:discussion}

Two of the closed-request classes in Section~\ref{sec:results:closed} are findings
rather than bookkeeping: both are failures of reasoning \emph{across} units of work,
invisible to any gate examining one request at a time, and each yields a remedy
specific enough to implement.

\subsection{Finding A: dispatch never checks whether the work is already done}

All \ddrClosedMrsByCauseDuplicateWork{} duplicate-work requests correctly
implemented changes already delivered, by two sub-mechanisms. In
\ddrClosedDuplicatesSupersededByHuman{} cases a scheduled agent-improvement job
filed issues, the maintainer implemented those same recommendations by hand within
the hour, the issues stayed labelled ready, and the orchestrator dispatched agents
two days later. The remaining case involved no human: the same job filed a duplicate
of \emph{its own} proposal, two weeks after the pipeline had merged the original.

The second is the instructive one, because the obvious diagnosis --- people forget
to close issues after working outside the pipeline --- does not cover it. Dispatch
rests on issue state being a true description of the world, and nothing validates it
against the world, \textbf{not even against the pipeline's own merged output}. The
remedy is concrete: before dispatching, check whether the issue is still open,
whether related requests have merged, whether the diff would be empty. That would
have prevented \ddrClosedMrsByCauseDuplicateWork{} of \ddrBotMrsClosed{} closures.

\subsection{Finding B: dependency state is written once, never revalidated}

The \ddrClosedMrsByCauseDependencyOrdering{} dependency-ordering requests are
decomposition children dispatched before their prerequisites existed, and the
decisive observation is internal to the data: two children of the same parent,
indexed second and third of three, were implemented on the same day --- impossible
under correct ordering, since the third cannot begin before the second merges. A
gate for this exists, in which children with unmet prerequisites await a promotion
poll; these children had prerequisites and never entered that state, so it never
engaged. Dependencies were computed once, at decomposition, and never rechecked
against what had merged. Revalidating them at dispatch would have prevented the
remaining \ddrClosedMrsByCauseDependencyOrdering{} closures.

\subsection{A planning step across changes}

Findings~A and~B converge with Section~\ref{sec:results:defects}, and the
convergence is the argument. The metadata-schema chain showed cost arriving in the
seam \emph{between} requests --- its foundational request merged fully autonomously
and clean, and the repairs landed in those built on top of it --- while Finding~B
shows work firing \emph{before its prerequisite}. In all three the fault lies in the
relationship between units of work rather than inside any one, which is what a
per-request review cannot see.

This is the empirical case for making planning an explicit stage, as Open
SWE~\cite{openswe} does: a planner reasoning over related changes --- their order,
their overlap, whether any is already satisfied --- addresses all three together,
where per-request checks address none.

\subsection{A disprove-it pass in review, and what it costs}

Review is the largest single per-request cost centre in
Table~\ref{tab:cost-by-role}, comparable to implementation rather than dominant
over it (Section~\ref{sec:results:roles}), so precision in review remains a
first-order cost lever even though it is not the runaway one an uncorrected
per-key division suggests. It is also where this deployment repeatedly failed: the
reviewer prompt was re-tightened at least five times over the window and the
false-positive problem was never solved. The known remedy is the staged
disprove-it pass, in which a cheap pass flags candidates and deeper agents drop
the claims that do not survive
scrutiny~\cite{doordash-dashbench,refute-or-promote}.

We can do what the sources mostly do not, which is price it. DoorDash's measured
comparison puts their staged reviewer at roughly \emph{five times} the cost per
pull request of a single-pass baseline, buying some twenty absolute points of
weighted recall. A fivefold multiplier on a cost centre already comparable to
implementation would make review unambiguously the dominant one, so the
recommendation to a practitioner is not ``adopt the staged pass'' but ``adopt it
knowing what it does to your cost structure'' --- and knowing that the structure
you think you have may be an artifact of dividing one API key's bill by another's.

\subsection{A richer actionability gate --- and what it cannot fix}

Triage is nearly free: orchestration bills \$\ddrCostByKeyORCHESTRATOR{} in total,
so spending more on deciding \emph{whether} to attempt an issue costs almost
nothing relative to attempting it. With
\ddrEscalationRatePct\% of requests escalating and
\ddrPreMergeHumanInterventionRatePct\% needing a human commit, scope misjudgement
justifies the spend, and issue-quality signals of the kind
Sayagh~\cite{issue-quality-signals} derives are the obvious content for such a
gate; calibrated escalation thresholds~\cite{escalation-calibration} bear on the
same decision.

It would \emph{not} have caught Finding~A. The orchestrator judged those issues
actionable correctly: they were well-formed, well-scoped, and exactly what an
actionability model rewards. The defect was in the world, not in the issue. Such a
gate reasons about whether an issue is answerable; it cannot know whether it has
already been answered.

\subsection{Instrument the platform, not the agent}

The pattern in Section~\ref{sec:results:instrumentation} is structural rather
than a matter of diligence: what the forge and the biller record is not contingent
on anyone's cooperation, and everything that was contingent produced nothing in five
months. Two pieces of advice follow. \textbf{Capture merge-request commit lists at merge
time, or disable squashing on agent branches}: squash-on-merge destroys the only
evidence from which agent autonomy can be measured, and silently, since a squashed
repository reports perfect autonomy as an artifact. And \textbf{treat forge state
as perishable} --- issues get deleted, branches garbage-collected, APIs stop
serving. Commit the extract.

One unmeasured observation belongs with this. The pipeline ran on stock forge CI and
issue labels (Section~\ref{sec:system}); we claim only that a dedicated platform is
not required, but a pipeline built from CI jobs and labels is one whose activity the
forge already records.

\subsection{What autonomy did and did not buy}

Pre-merge intervention fell to \ddrPreMergeInterventionRateByRegimeRThreePct\% by
the final regime, measured on data the forge produces without agent cooperation --- a
real improvement.

It is not a productivity result, and this study does not contain one: human
commits are not classified by intent (Section~\ref{sec:threats}), documentation
synchronisation is overhead a human-authored change would not have incurred in the
same form, and the human-authored requests have no effort figure to compare
against. The narrower claim is the useful one:
autonomous operation reached a state where most merged changes needed no human
commit, at single-digit to low double-digit dollars each, in a repository with
users --- and the residual costs sit in review, documentation and coordination
rather than in writing the code.

\section{Threats to Validity}
\label{sec:threats}

\subsection{Construct validity}

Our intervention measure counts \emph{any} human commit on a branch, not only a
corrective one: a rename, a lint fix or a conflict resolution registers identically
to a repair of broken logic. \ddrPreMergeHumanInterventionRatePct\% is therefore an
upper bound on how often the agent needed rescuing, and \ddrAgentOnlyRatePct\% a
lower bound on autonomy. Classifying commits by intent would need the same manual
inspection the defect audit needed (Section~\ref{sec:method:defects}), which we do
not attempt. One request turns on whether a human-authored merge commit counts, so
both figures are reported rather than one chosen:
\ddrPreMergeHumanInterventionRatePct\% excluding merge commits,
\ddrPreMergeHumanInterventionRateInclMergesPct\% including them.

Autonomy is also counted per request rather than per unit of change. If agent
requests are systematically smaller than human ones the share overstates the work
carried autonomously, and an agent-only request may be a small one. Per-request diff
statistics are not in the dataset, so this is a stated limitation rather than a
correction.

The defect figure is a lower bound from a proxy of unknown recall and visibly
imperfect precision (Section~\ref{sec:results:defects}). It must not be read as a
rate, and structurally cannot be: the verdicts file declares its basis and the
package emits the rate as unmeasured.

The corrected cost ratios are ranges because the agent share of a two-population
key's cost is estimated, not observed (Section~\ref{sec:method:population}). A
reader who rejects the assumption behind the wrapper-based estimator is left with
the proration bound alone, the weaker end of every range we publish. And every cost
figure describes the model mix as it ran (Section~\ref{sec:results:roles}), not as
documented; a reader deploying the latter would not reproduce these amounts.

\subsection{Internal validity}

Regime denominators are unequal --- \ddrMergedBotMrsByRegimeROne{},
\ddrMergedBotMrsByRegimeRTwo{} and \ddrMergedBotMrsByRegimeRThree{} merged
requests --- and we make no significance claim about the
\ddrPreMergeInterventionRateByRegimeROnePct\%
$\rightarrow$ \ddrPreMergeInterventionRateByRegimeRThreePct\% trend. Its mechanism
is confounded: the pipeline improved, \emph{and} the human author was building the
CI system itself on agent branches during R1, so several of R1's human commits are
pipeline construction rather than rescue. Both readings support ``early operation
needed more hands''; neither isolates agent capability.

Unresolved requests would sit in the merge-rate denominator, counting toward the
total without ever resolving. This has no effect on the reported window --- every
bot request in it is merged or closed, none still open --- but the measure is
edge-sensitive and a longer window will meet it.

Two of the authors built the pipeline they measure. We mitigate this where the
design allows and not otherwise: every reported figure derives from what the forge
and the biller record independently of us
(Section~\ref{sec:results:instrumentation}), which is why no figure rests on agent
self-report. The defect adjudication is the exception, being a human judgement
made by an author, and its output is published as a bound rather than a rate.

\subsection{External validity}

One repository, one team, largely one human author, one application domain, one
model vendor and one CI platform. Every claim should be scoped accordingly. The
transferable material is the instrumentation lesson, the requirement to declare
each billed key's population before dividing one key's cost by another's
(Section~\ref{sec:method:population}), and the cost \emph{structure} --- generation
a minority of the bill, review and documentation of the same order as
implementation --- not the absolute figures or the exact ratios, which are
properties of this codebase, this agent configuration and this price list.

\subsection{Reliability of the measurement apparatus}

Most of the window is backfill, and snapshot-derived cost diverges from billed cost
by a factor that is not a correctable offset, so it is never used as a cost
(Sections~\ref{sec:method:cost} and~\ref{sec:method:reliability}).

We report the analysis errors as a validity finding rather than as an apology. Four
absence-as-zero defects reached working code
(Section~\ref{sec:method:absence}); each was locally idiomatic, none was caught by
review, and only a test asserting the \emph{absence} case caught any.

A fifth is a different failure and the more instructive one. An invocation count
and a token total covering \ddrInvocationRecordDays{} and \ddrOutputTokenDays{}
days were written as though one had produced the other
(Section~\ref{sec:method:reliability}). Neither figure was wrong; the sentence
joining them was. \textbf{Coverage conflation escapes any absence-as-zero check},
because nothing is absent and nothing is zero --- two correct measures over
different denominators simply read as one.

A third class is the one we would warn a reader about hardest, because every
instance produces a figure that looks right. Each is a correct computation over
the wrong \emph{population}, clock or window: a ratio taken across two billed
keys whose CI rules serve different request populations overstates the numerator
up to twofold (Section~\ref{sec:method:population}); escalation counted from
label state at an observation rather than from label occurrence undercounts it by
the requests escalated and cleared between observations,
\ddrEscalatedTotalBySnapshot{} against \ddrEscalatedTotal{}; and a cost total
summed outside the analysis window every other source honours is not the window's
cost. Nothing here is absent and nothing is zero, so no absence check reaches any
of it.

We expect all three classes to generalise, the later ones more than the first: in
a study whose subject is measurement, how the measurements can fail is itself
evidence. The defences are structural rather than arithmetic --- generate each
coverage figure so a sentence pairing two must name both; declare each key's
population so a ratio cannot silently cross one; and assert each assumption as a
test over real data rather than as a sentence in a comment.

\section{Conclusion}
\label{sec:conclusion}

An autonomous issue-to-merge pipeline ran for three months against a production
research data management application, carrying \ddrAgentOnlyRatePct\% of its merged
changes from issue to merge-ready with no human commit on the branch, at
single-digit to low double-digit dollars per merged change inclusive of review,
testing and documentation. Implementation accounted for
\ddrCoderShareOfBotAttributablePct\% of the cost attributable to those requests,
so generation --- the part benchmarks price --- was the minority of the bill,
with review comparable to it and documentation synchronisation of the same order.
Establishing even that required declaring which requests each API key could bill
against, because the review and documentation jobs also served human-authored
work and no billing export says so. Of the agent-authored requests that never
merged, none failed on code quality; all traced to pipeline state no per-request
gate could see.

The transferable lesson is about measurement rather than about agents.
Instrumentation depending on agents or operators to volunteer data does not survive
a real deployment; instrumentation derived from what the forge and the biller record
anyway does. Build the second kind first, and capture it before the platform
discards it.

\section*{Data Availability}

The analysis package and its inputs are public at
\url{https://gitlab.com/heytul/paper-agents},
under Apache-2.0 (code) and CC-BY-4.0 (data): daily aggregates, the pre-squash
commit extract, the adjudicated defect verdicts, and the closed-request taxonomy,
with human identities pseudonymised. Release v1.0.1, the version reported here, is
archived together with the pseudonymised inputs at
\url{https://doi.org/10.48700/6fgsq-zhp60}. The pipeline is public separately as a
generalised artifact at \url{https://gitlab.com/cxi-lmai/ci-agent-platform} under
the PolyForm Noncommercial License 1.0.0; the \ddrPipelineAgentCount{} agent
definitions and \ddrPipelineShellLines{} lines of shell counted in
Section~\ref{sec:system} are its commit \texttt{06a14d6}. Every statistic here is generated from those inputs by
one command, and a build check fails on a hardcoded figure.

Three inputs are shipped rather than regenerated, because no rerun reproduces
them: the pre-squash commit histories, which squashing destroyed; the descriptions
of five issues behind Section~\ref{sec:results:closed}, since deleted; and the
defect verdicts and closure causes, which are human judgements.

\section*{Acknowledgment}

\textbf{Use of generative AI.} Claude (Anthropic) was used in preparing this work:
it drafted and revised text in every section, wrote and tested the analysis package
that generates each statistic and figure, and assisted in compiling and verifying
the bibliography. The authors directed that use, checked every claim against the
generated figures and the records they derive from, and take full responsibility
for the content. The pipeline under study also runs on Claude models; that use is
the subject of the paper, not of this disclosure.

\label{page:mainTextEnd}
\bibliographystyle{IEEEtran}
\bibliography{references}

\begin{thebibliography}{10}
\providecommand{\url}[1]{#1}
\csname url@samestyle\endcsname
\providecommand{\newblock}{\relax}
\providecommand{\bibinfo}[2]{#2}
\providecommand{\BIBentrySTDinterwordspacing}{\spaceskip=0pt\relax}
\providecommand{\BIBentryALTinterwordstretchfactor}{4}
\providecommand{\BIBentryALTinterwordspacing}{\spaceskip=\fontdimen2\font plus
\BIBentryALTinterwordstretchfactor\fontdimen3\font minus
  \fontdimen4\font\relax}
\providecommand{\BIBforeignlanguage}[2]{{%
\expandafter\ifx\csname l@#1\endcsname\relax
\typeout{** WARNING: IEEEtran.bst: No hyphenation pattern has been}%
\typeout{** loaded for the language `#1'. Using the pattern for}%
\typeout{** the default language instead.}%
\else
\language=\csname l@#1\endcsname
\fi
#2}}
\providecommand{\BIBdecl}{\relax}
\BIBdecl

\bibitem{agentless}
C.~S. Xia, Y.~Deng, S.~Dunn, and L.~Zhang, ``Agentless: Demystifying
  {LLM}-based software engineering agents,'' 2024.

\bibitem{autocoderover}
Y.~Zhang, H.~Ruan, Z.~Fan, and A.~Roychoudhury, ``{AutoCodeRover}: Autonomous
  program improvement,'' 2024.

\bibitem{swebench}
C.~E. Jimenez, J.~Yang, A.~Wettig, S.~Yao, K.~Pei, O.~Press, and K.~Narasimhan,
  ``{SWE-bench}: Can language models resolve real-world {GitHub} issues?'' in
  \emph{International Conference on Learning Representations (ICLR)}, 2024.

\bibitem{aidev}
H.~Li, H.~Zhang, and A.~E. Hassan, ``{AIDev}: Studying {AI} coding agents on
  {GitHub},'' Feb. 2026.

\bibitem{task-stratified}
G.~Pinna, J.~Gong, D.~Williams, and F.~Sarro, ``Comparing {AI} coding agents: A
  task-stratified analysis of pull request acceptance,'' Feb. 2026.

\bibitem{where-agents-fail}
R.~Ehsani, S.~Pathak, S.~Rawal, A.~Al~Mujahid, M.~M. Imran, and P.~Chatterjee,
  ``Where do {AI} coding agents fail? an empirical study of failed agentic pull
  requests in {GitHub},'' Jan. 2026.

\bibitem{security-teammates}
M.~L. Siddiq, X.~Zhao, V.~C. Lopes, B.~Casey, and J.~C.~S. Santos, ``Security
  in the age of {AI} teammates: An empirical study of agentic pull requests on
  {GitHub},'' Jan. 2026.

\bibitem{why-merged-rejected}
S.~R.~O. Peralta, F.~Hoshi, H.~Washizaki, N.~Ubayashi, I.~Kondo, Y.~Higo,
  H.~Mukai, N.~Yoshida, K.~Kusama, H.~Tanaka, and Y.~Fan, ``Why are agentic
  pull requests merged or rejected? an empirical study,'' May 2026.

\bibitem{doordash-reviewer}
{DoorDash Engineering}, ``How {DoorDash} built an {AI} code reviewer engineers
  actually listen to,''
  \url{https://careersatdoordash.com/blog/doordash-built-an-ai-code-reviewer-engineers-actually-listen-to/},
  2026, accessed 2026-08-04.

\bibitem{doordash-dashbench}
------, ``How we learned to trust our {AI} code reviewer at {DoorDash},''
  \url{https://careersatdoordash.com/blog/how-we-learned-to-trust-our-ai-code-reviewer-at-doordash/},
  2026, accessed 2026-08-04.

\bibitem{refute-or-promote}
A.~Agarwal, ``Refute-or-promote: An adversarial stage-gated multi-agent review
  methodology for high-precision {LLM}-assisted defect discovery,'' Apr. 2026.

\bibitem{openswe}
{LangChain}, ``Introducing {Open SWE}: An open-source asynchronous coding
  agent,''
  \url{https://www.langchain.com/blog/introducing-open-swe-an-open-source-asynchronous-coding-agent},
  Aug. 2025, accessed 2026-08-04.

\bibitem{escalation-calibration}
M.~DosSantos~DiSorbo and H.~Ju, ``Act or escalate? evaluating escalation
  behavior in automation with language models,'' Mar. 2026.

\bibitem{issue-quality-signals}
M.~Sayagh, ``What makes a {GitHub} issue ready for {Copilot}?'' Dec. 2025.

\bibitem{copilot-coding-agent}
{GitHub}, ``About {GitHub} {Copilot} cloud agent,''
  \url{https://docs.github.com/en/copilot/concepts/agents/coding-agent/about-coding-agent},
  2026, accessed 2026-08-04.

\bibitem{openhands}
X.~Wang \emph{et~al.}, ``{OpenHands}: An open platform for {AI} software
  developers as generalist agents,'' 2024.

\bibitem{gitlab-duo}
{GitLab}, ``{GitLab} {Duo},'' \url{https://docs.gitlab.com/user/gitlab_duo/},
  2026, accessed 2026-08-04.

\bibitem{faster-than-review}
H.~He, S.~Agarwal, Y.~Denisov-Blanch, P.~Azaletskiy, S.~Koyejo, and
  B.~Vasilescu, ``{AI} writes faster than humans can review: A longitudinal
  study of an enterprise 2x mandate,'' Jul. 2026.

\end{thebibliography}
\label{page:referencesEnd}

\end{document}